\documentclass{article}
\usepackage{iclr2027_conference,times}
\providecommand{\arxivversion}{1}
\ifnum\arxivversion=1 \iclrfinalcopy\fi
\usepackage{amsmath,amssymb,amsthm}
\usepackage{graphicx}
\usepackage{booktabs}
\usepackage[colorlinks=true,linkcolor=blue,citecolor=blue,urlcolor=blue]{hyperref}
\hypersetup{pdftitle={Zero-Budget Denoising for Optimizing Differentially Private Synthetic Data Generation}}
\usepackage{xcolor}
\usepackage{caption}
\usepackage{subcaption}
\usepackage{algorithm}
\usepackage[noend]{algorithmic}
\usepackage{multirow}
\usepackage{enumitem}
\usepackage{microtype}

\theoremstyle{plain}
\newtheorem{theorem}{Theorem}
\newtheorem{proposition}{Proposition}

\theoremstyle{definition}
\newtheorem{definition}{Definition}

\newcommand{\R}{\mathbb{R}}
\newcommand{\E}{\mathbb{E}}
\newcommand{\norm}[1]{\left\lVert#1\right\rVert}
\newcommand{\hh}{\hat{h}}
\newcommand{\htil}{\tilde{h}}
\newcommand{\Lg}{\mathbf{L}}
\newcommand{\eps}{\varepsilon}
\newcommand{\GRMLE}{\textsc{GRE}}
\newcommand{\dfscale}{c_{\mathrm{df}}}

\newcommand\review[1]{
{\color{red}
{\textbf{Review:}
{\em#1}}}}
\newcommand\resolve[1]{
{\color{cyan}
{\textbf{Resolve:}
{\em#1}}}}

\newcommand{\tlp}[1]{{\color{red} [Tancrede: #1]}}

\newcommand{\switch}[1]{%
   \ifthenelse{\equal{#1}{0}}{\renewcommand{\review}[1]{}}{}
   \ifthenelse{\equal{#1}{0}}{\renewcommand{\resolve}[1]{}}{}
   \ifthenelse{\equal{#1}{0}}{\renewcommand{\tlp}[1]{}}{}}
\switch{0}

\newcommand{\figorbox}[2]{%
  \IfFileExists{#1}{\includegraphics[width=#2]{#1}}%
  {\fbox{\parbox[c][3cm][c]{0.8\textwidth}{\centering[figure pending]}}}}

\title{Zero-Budget Denoising for Optimizing\\
Differentially Private Synthetic\\
Data Generation}

\ifnum\arxivversion=1
\author{%
  Weizhao Jin$^{1}$, Tancr\`ede Lepoint$^{1}$ \\
  $^{1}$Amazon Web Services \\
  \texttt{\{wzhaojin, tlepoint\}@amazon.com}
}
\else
\author{%
  Anonymous Authors\\
  Under review\\
}
\fi

\ifnum\arxivversion=1 \fi
\IfFileExists{tables/proxy_corr_macros.tex}{

}{}
\begin{document}
\maketitle
\ifnum\arxivversion=1 \lhead{}\renewcommand{\headrulewidth}{0pt}\fi

\begin{abstract}
Private Evolution (PE) is an API-only framework for differentially
private (DP) synthetic text (Lin et al., 2024). Each PE iteration spends privacy budget on a noisy
nearest-neighbor vote histogram used to select synthetic candidates. We show
that this histogram is under-utilized and can be denoised without additional privacy loss under the PE framework: the denoiser is DP post-processing of the noisy histogram, the synthetic candidate graph, and the public vote sum constraints. Our estimator, \GRMLE{}, solves one convex program that combines the sum-to-$N$ simplex constraint with Laplacian smoothness on the candidate kNN graph. These are complementary: the simplex constraint preserves the known total but ignores geometry, while the graph penalty uses geometry but does not enforce the histogram constraints. Empirically, histogram error minimization, one-shot ranking accuracy maximization, and closed-loop PE generation quality are not strictly connected. We therefore set the smoothing strength by a degrees-of-freedom rule aimed at closed-loop generation quality. In end-to-end runs with top-$N$ selection, \GRMLE{} improves MAUVE over AugPE on AG News at all four privacy budgets and lowers it on DBpedia; the benefit is dataset-dependent and we report both outcomes.
\end{abstract}

\section{Introduction}
\label{sec:intro}

Differentially private (DP) synthetic text lets data holders share the
statistical value of sensitive dataset without exposing individuals
\citep{dwork2014algorithmic,hu2024sok}. A recent trend is to use DP as a privacy-preserving mechanism to generate synthetic versions of sensitive data to unblock enterprise or research use-cases. Private Evolution (PE)~\citep{lin2024pe} and its text
instantiation AugPE~\citep{xie2024augpe} have emerged as the leading
solution to this new privacy-preserving synthetic data generation paradigm. PE requires only black-box inference to an LLM: it draws an
initial population of synthetic samples, and then iteratively (i)~scores each
synthetic candidate by how many private examples have it as their nearest
neighbor in an embedding space, (ii)~releases this vote histogram under
a DP mechanism (e.g. Gaussian mechanism), and (iii)~keeps or resamples the high-scoring candidates and produce variants of them into the next generation.

The single point where private data is used in the algorithm is the vote histogram, where its $L_2$ sensitivity is $\sqrt2$ (replacing a private record moves its vote between two bins; the size $N$ being fixed and public), so $T$ iterations compose, via zero-concentrated DP
\citep{bun2016concentrated}, to a total budget of $T$ DP releases. This
makes the histogram the only statistic where privacy is consumed. However, the typical PE algorithms consumes this statistic nearly raw: it clips the noisy counts at zero, then ranks (in AugPE) or resamples (in base PE). The current paradigm of PE ignores several properties from the released DP statistic including both the known vote total and the embedding geometry of the candidates if represented in a graph, which together can determine how the clean histogram can plausibly look to improve synthetic data generation quality. The recent MAPLE framework~\citep{chien2026maple} improves PE during initialization, grounding the first generation in DP-extracted tabular metadata and in-context examples; it however does not address how to consume each histogram effectively during PE. Our work is complementary to existing PE algorithms: it improves synthetic data selection by solving a constrained graph smoothing program with structures available in the released DP histograms and other public attributes without consuming additional privacy budget per post-processing property of DP.

Independently, the PE-means line of work~\citep{pemeans2026} observes that for PE the noisy histogram can be projected onto the simplex $\{x\ge 0,\ \mathbf{1}^\top
x=N\}$, the maximum-likelihood estimate under the public non-negativity and sum-to-$N$ constraints, at no privacy cost, and reports gains in downstream clustering loss. However, this projection is permutation-invariant: it treats the histogram as an unordered bin collection of counts and ignores the embedding geometry entirely. Conversely, classical graph signal denoising exploits geometry but ignores the histogram constraint.

\paragraph{Contributions.} In our work, we combine the two, choose the
smoothing strength for selection rather than for estimation, and evaluate the resulting
selection step for PE, which uses no additional private queries:
\begin{enumerate}[leftmargin=1.4em]
\itemsep2pt
\item \textbf{A post-processing Graph-Regularized Estimator (\GRMLE{}).} We formulate
histogram denoising as a single convex program (\S \ref{sec:method}) that couples
the exact sum-to-$N$ simplex projection with Laplacian smoothness over the
synthetic kNN graph. Under the public-$N$ threat model convention, this selection step is post-processing of the released histogram and synthetic population, so it costs no additional privacy loss per post-processing of DP (Proposition~\ref{prop:pp}).
\item \textbf{3-way misaligned objectives among estimation, selection, and closed-loop generation.} The best smoothing strength $\lambda$ depends on
the objective empirically where the three objectives misalign. We notice that minimizing estimation error (MSE) calls for much less smoothing than maximizing one-shot selection accuracy: the MSE-optimal $\lambda$ for the constrained estimator is smaller than the ranking-optimal one. The closed loop generation, in turn,
requires less smoothing than one-shot ranking: smoothing enough to sharpen a
single selection round can over-concentrate the population and restrict exploration across PE generations. We give an effective-degrees-of-freedom rule
(\S\ref{sec:lambda}) that targets the closed loop. Its single constant is fixed once and is not tuned per dataset or budget.
\item \textbf{Empirical results at no extra privacy cost, including negative ones.}
On a synthetic microbenchmark (\S\ref{sec:est}), \GRMLE{} lowers the normalized MSE of AugPE's clipped histogram by $10\times$ at $\rho=0.004$ ($\eps=0.41$), and improves top-$k$ selection agreement over AugPE at every budget. End-to-end with top-$N$ selection, \GRMLE{} improves MAUVE over AugPE on AG News at all four budgets and lowers it on DBpedia at all four. We report both outcomes and have no rule, computed from DP outputs, that predicts which applies to a new corpus. 
\end{enumerate}

\section{Preliminaries}
\label{sec:bg}

\paragraph{Differential privacy.}
We work in the \emph{bounded} model: datasets $D,D'$ are \emph{neighbors}
($D\simeq D'$) if one is obtained from the other by replacing a single record, so
the size $|D|=|D'|=N$ is fixed and public.

\begin{definition}[$(\eps,\delta)$-DP~\citep{dwork2006calibrating}]
\label{def:dp}
A randomized mechanism $\mathcal A$ is $(\eps,\delta)$-DP if for all neighbors
$D\simeq D'$ and all measurable $S\subseteq\mathrm{range}(\mathcal A)$,
\[
\Pr[\mathcal A(D)\in S]\;\le\; e^{\eps}\,\Pr[\mathcal A(D')\in S]+\delta .
\]
\end{definition}

\begin{definition}[Zero-concentrated DP~\citep{bun2016concentrated}]
\label{def:zcdp}
$\mathcal A$ is $\rho$-zCDP if for all neighbors $D\simeq D'$ and all orders
$\alpha\in(1,\infty)$, the R\'enyi divergence satisfies
$D_\alpha\!\big(\mathcal A(D)\,\|\,\mathcal A(D')\big)\le \rho\,\alpha$.
\end{definition}

\noindent We use three standard facts \citep{dwork2014algorithmic,bun2016concentrated}.
(i) The Gaussian mechanism releasing a query of $L_2$ sensitivity $\Delta$ with
noise $\mathcal N(0,\sigma^2 I)$ is $\rho$-zCDP with $\rho=\Delta^2/(2\sigma^2)$.
(ii) \emph{Post-processing}: any data-independent map of a $\rho$-zCDP output is
$\rho$-zCDP, and \emph{composition} is additive ($k$ releases give $\sum_i\rho_i$).
(iii) $\rho$-zCDP implies $\big(\rho+2\sqrt{\rho\log(1/\delta)},\,\delta\big)$-DP for
every $\delta>0$. We report privacy in $\rho$ and use (iii) only for cross-reference.

\paragraph{Private Evolution and the vote histogram.} Let $X=\{x_i\}_{i=1}^N$ be
the private embeddings and $S_t=\{s_j\}_{j=1}^{M}$ the synthetic population at
iteration $t$. The vote histogram $h\in\R^{M}$ counts, for each synthetic
point, how many private points have it as their nearest neighbor:
\begin{equation}
h_j \;=\; \bigl|\{\, i : j=\arg\min_{j'}\, d(x_i, s_{j'}) \,\}\bigr|,
\qquad \textstyle\sum_j h_j = N .
\end{equation}

PE releases $\htil = h + \mathcal N(0,\sigma^2I)$ with
$\sigma=1/\sqrt{\rho_t}$ for a per-iteration budget $\rho_t$, then
selects: AugPE~\citep{xie2024augpe} and MAPLE~\citep{chien2026maple} keep the $N_{\mathrm{syn}}$
highest-scoring text candidates (top-$N$ selection, after the
target synthetic-set size). Selected candidates are paraphrased by a variation API
into the next population. Over $T$ iterations the total budget is
$\rho=\sum_t\rho_t$; AugPE splits it uniformly, $\rho_t=\rho/T$.

Top-$N$ is a lossy decoder of the released histogram:
after sorting it keeps only which bins lie above the cutoff and discards the
margins, so released noisy counts $\{101,100,99,98\}$ and $\{500,10,9,8\}$ are treated as
equally decisive even though the second is far stronger evidence. In this work, we improve this selection step by recovering the noisy voting histograms using post-processing property of DP with constraints inherent with histogram as well as the smoothness of embedding graph.

\section{Method: Graph-Regularized Constrained MLE}
\label{sec:method}

\subsection{Observations}
\begin{proposition}[Post-processing of DP histograms]
\label{prop:pp}
Given any PE iteration $t$, suppose the mechanism releasing $\htil_t$ is
$\rho_t$-zCDP, and that the candidate set, its embeddings \tlp{Embeddings are deterministic based on candidate set}, the graph $\Lg_t$ \tlp{What is this graph? It only depends on $C_t$}, and the vote total
$N$ are public. Then, post-processing estimations that depends only on
$(\htil_t,\Lg_t,N)$ incur no additional privacy loss beyond the release of $\htil$.\tlp{This proposition is very specific when it's just a general DP post-processing.}
\end{proposition}

The clean histogram $h$ has two exploitable structures available without consuming additional privacy budget (see Proposition~\ref{prop:pp}):
1) Count constraint. $h\in\Delta_N:=\{x\in\R^M: x\ge 0,\ \mathbf 1^\top
x=N\}$ where, following typical PE assumptions, we treat $N$ as public; 2) Graph
smoothness (an assumption). Nearby candidates attract nearest-neighbor votes from
overlapping private neighborhoods, so we assume that $h$ varies smoothly over the kNN graph. The assumption can fail: neighbors can have Voronoi cells of different sizes, and hence different counts. Let $W$ be the kNN adjacency of the synthetic embeddings \tlp{Shouldn't that be in preliminaries?}, $D$ its degree matrix,
and $\Lg=I-D^{-1/2}WD^{-1/2}$ the normalized Laplacian. Smoothness is measured by
$h^\top \Lg h=\tfrac12\sum_{i,j}W_{ij}\big(h_i/\sqrt{d_i}-h_j/\sqrt{d_j}\big)^2$~\citep{dong2016learning}, which compares degree-normalized counts. We use the normalized form because its spectrum lies in $[0,2]$ for every pool, which fixes the solver step size. The combinatorial Laplacian $D-W$, which compares raw counts, is an alternative.

\subsection{Denoised Histogram Estimator}
\begin{figure}[ht!]
\centering
\figorbox{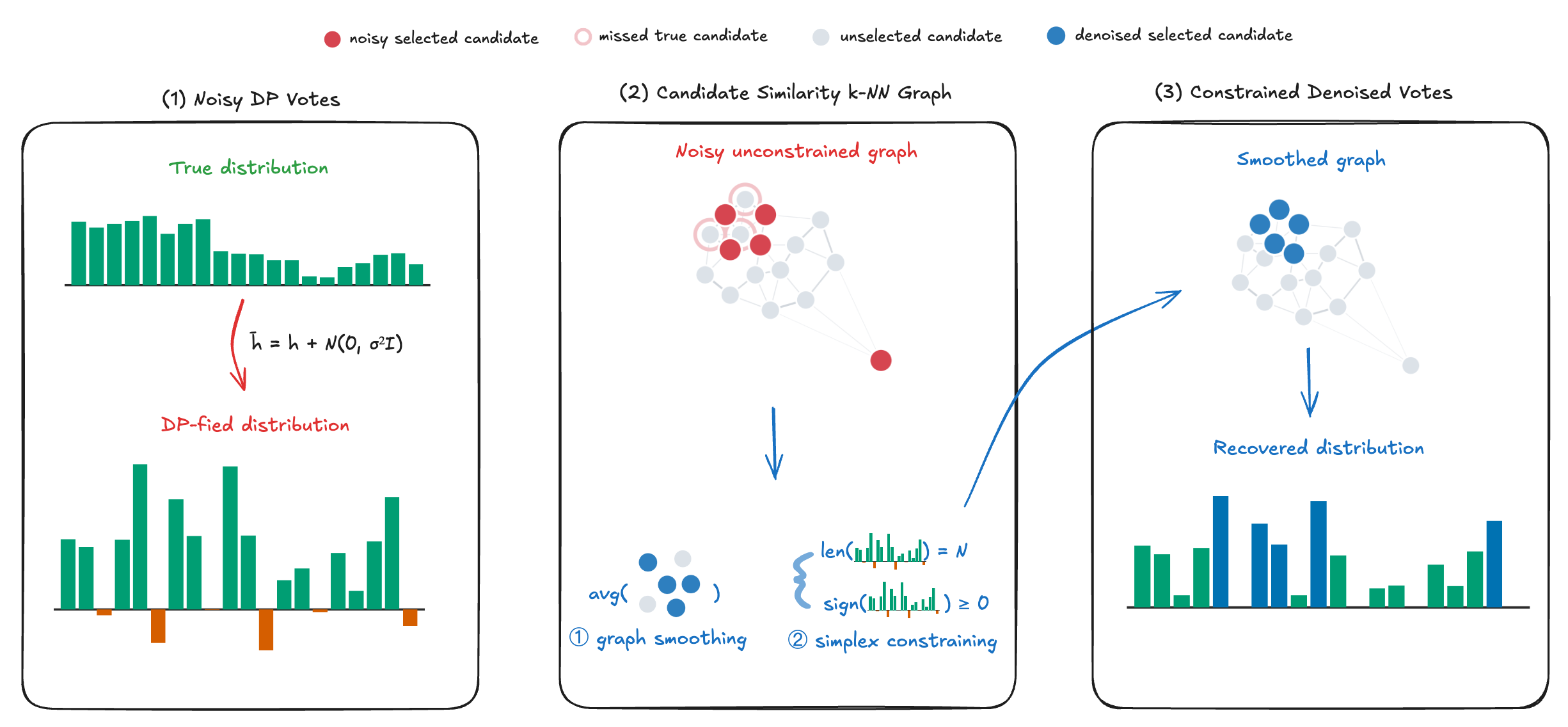}{\textwidth}
\caption{\GRMLE{} selection pipeline.
(1) The differentially private nearest-neighbor vote histogram $h$ is released under the
Gaussian mechanism as $\htil=h+\mathcal N(0,\sigma^2I)$ (where some counts
can be negative due to DP noises); (2) On the candidate $k$-NN similarity graph, \GRMLE{} smooths counts over its graph neighbors and apply constraints; (3) The denoised estimate $\hh$ recovers the true high-vote candidates (blue) as a non-negative histogram summing to $N$. All results are post-processing of the same DP release.}
\label{fig:grmle}
\end{figure}
We estimate the clean histogram by the following constrained
program:
\begin{equation}
\hh \;=\; \arg\min_{x\in\Delta_N}\ \tfrac12\norm{x-\htil}_2^2 \;+\;
\tfrac{\lambda}{2}\, x^\top \Lg\, x,
\label{eq:grmle}
\end{equation}

where $x$ is the estimate of the clean counts $h$, $x\in\Delta_N$ imposes the non-negativity and sum-to-$N$ constraints,
and $\lambda\ge 0$ is the weight of the graph smoothness penalty.

One thing to note is that under replacement (bounded-DP) adjacency where the dataset size $N$ is fixed, a neighbor is formed by swapping one private record for another, hence the $L_2$ norm of that change results in a sensitivity of $\sqrt{1^2+1^2}=\sqrt2$, rather than the original sensitivity of $1$.

\begin{algorithm}[t]
\caption{Private Evolution with \GRMLE{} (the \colorbox{blue!16}{\,shaded\,}
steps are from \GRMLE{})}
\label{alg:pe-grmle}
\providecommand{\hlstep}[1]{\colorbox{blue!9}{\makebox[\dimexpr\linewidth-2\fboxsep\relax][l]{#1}}}
\begin{algorithmic}[1]
\STATE \textbf{Input:} private set $X$ ($|X|{=}N$), embedder $\phi$, generator $\mathcal G$, iterations $T$, budgets $\{\rho_t\}$, selection kept size $N_{\mathrm{syn}}$, variations $L$
\STATE $C_1 \leftarrow M{=}L\,N_{\mathrm{syn}}$ initial samples from $\mathcal G$ \hfill// no private data
\FOR{$t = 1$ \TO $T$}
  \STATE $h_j \leftarrow \big|\{x \in X : j=\arg\min_{c\in C_t}\|\phi(x)-\phi(c)\|\}\big|$ \hfill// NN votes, $\mathbf 1^\top h{=}N$
  \STATE  $\htil_t \leftarrow h + \mathcal N(0,\sigma_t^2 I)$ \hfill// Gaussian mechanism (only DP step)
  \STATE \hlstep{$\Lg_t \leftarrow$ normalized Laplacian of the kNN graph of $\phi(C_t)$ \hfill// public geometry}
  \STATE \hlstep{$\hat r \leftarrow |\mathrm{supp}(\Pi_{\Delta_N}\htil_t)|$;\ $\lambda^\star \leftarrow \arg\min_\lambda|\mathrm{df}(\lambda)-\hat r|$ \hfill// choose $\lambda$, Eq.~\eqref{eq:df}}
  \STATE \hlstep{$\hh \leftarrow$ FISTA on Eq.~\eqref{eq:grmle} with $\lambda^\star$, warm-start $\Pi_{\Delta_N}\htil_t$ \hfill// denoise}
  \STATE $S_t \leftarrow$ top $N_{\mathrm{syn}}$ of $C_t$ by $\hh$, or resample $N_{\mathrm{syn}}\propto\hh$ \hfill// selection
  \STATE $C_{t+1} \leftarrow S_t\,\cup\,\{L{-}1$ variations of each sample in $S_t$ via $\mathcal G\}$ \hfill// next pool, $|C_{t+1}|{=}M$
\ENDFOR
\STATE \textbf{return} $S_T$
\end{algorithmic}
\end{algorithm}

\begin{proposition}[Coupling of count-only and graph-only estimators]
\label{prop:gen}
The \GRMLE{} objective couples two count-denoising operations: the exact
simplex projection corresponding to the count-only MLE objective proposed by
\citep{pemeans2026}, and unconstrained Laplacian smoothing on the candidate
graph. When $\lambda=0$, \GRMLE{} reduces to the exact simplex projection onto
$\Delta_N$; without the constraint $x\in\Delta_N$, it reduces to the Laplacian smoother $(I+\lambda\Lg)^{-1}\htil$.
\end{proposition}

Figure~\ref{fig:grmle} and Algorithm~\ref{alg:pe-grmle} demonstrate the
pipeline: it combines the histogram count simplex constraints under the DP
noise and smoothness across candidate neighborhoods (as in Proposition~\ref{prop:gen}), where a denoised candidate voting histogram is recovered.

\begin{theorem}[Unconditional error reduction via smoothing]
\label{prop:mse}
Let $\hh_\lambda=(I+\lambda\Lg)^{-1}\htil$ with $\htil=h+\mathcal
N(0,\sigma^2I)$, and let $R(\lambda)=\E\norm{\hh_\lambda-h}^2$. If $\sigma>0$
and $\Lg\neq 0$, then there exists $\lambda>0$ with lower errors than the null estimate $\lambda=0$,
regardless of how non-smooth the true histogram is, as $R'(0)=-2\sigma^2\,\mathrm{tr}(\Lg)<0$.

\end{theorem}

Theorem~\ref{prop:mse} (proof in Appendix~\ref{app:proofs}) is a statement about the unconstrained linear smoother with a fixed $\lambda$. It does not cover the simplex-constrained estimator~\eqref{eq:grmle}, a data-dependent $\lambda$, the ranking of $\hh$, or multi-round generation. We use it only as motivation. First, the first-order gain scales with the noise power $\sigma^2\propto 1/\rho_t$, so smoothing has the most room to help at tight budgets. Second, near $\lambda=0$ the error falls at first order in $\lambda$, while the smoothing bias grows at second order (governed by $h^\top\Lg^2h$), so a small $\lambda$ lowers the error before the bias takes over.

The PE loop uses only the \emph{ranking} of $\hh$, and a smaller error does not guarantee a better ranking. The following proposition describes when per-mode shrinkage has room to help:

\begin{proposition}[Noise-dominated modes]
\label{prop:snr}
Write $\Lg=\sum_j\mu_j u_ju_j^\top$ with spectral coefficients $c_j=u_j^\top h$,
and let $\htil=h+\mathcal N(0,\sigma^2 I)$. Then:
\begin{enumerate}[leftmargin=1.6em,itemsep=1pt,topsep=1pt]
\item In mode $j$, the MSE-optimal shrinkage $a_j^\star=c_j^2/(c_j^2+\sigma^2)$
reduces its error by the factor $\sigma^2/(c_j^2+\sigma^2)$, which exceeds
$\tfrac12$ if and only if $\sigma^2>c_j^2$. Such a mode is considered noise-dominated.
\item The noise-dominated signal fraction
\begin{equation}
P(\sigma,\Lg,h)=\frac{\sum_j c_j^2\,\mathbf 1[\sigma^2>c_j^2]}{\sum_j c_j^2}\in[0,1]
\label{eq:snr}
\end{equation}
is non-decreasing in $\sigma$ (equivalently, as $\rho_t$ decreases).
\end{enumerate}
\end{proposition}

$P$ measures how much of the signal energy sits in modes where the noise variance exceeds the signal. $P$ is an oracle quantity. It uses the clean coefficients $c_j=u_j^\top h$, so it cannot be computed from DP outputs, and \GRMLE{} never uses it. It also ignores the eigenvalues $\mu_j$ and the simplex constraint, so it does not determine top-$N$ recovery or generation quality. We therefore do not use $P$ as a rule for when to apply \GRMLE{}.

We minimize the convex problem~\eqref{eq:grmle} by FISTA~\citep{beck2009fista}
with accelerated projected gradient using a fixed step $1/(1+2\lambda)$ and the
$O(M\log M)$ simplex projection of \citep{duchi2008projection}. Selection then ranks (top-$N$) or resamples proportionally on $\hh$.

Parts of the analysis above are machine-checked in Lean~\footnote{https://github.com/leanprover/lean4} (see Appendix~\ref{app:lean} for more details).

\subsection{Choosing $\lambda$: selection/generation is not just estimation}
\label{sec:lambda}
Now the hardest problem becomes choosing the smoothing strength $\lambda$. The smoother $S_\lambda=(I+\lambda\Lg)^{-1}$ shrinks each frequency $j$
by $1/(1+\lambda\mu_j)$, keeping the smooth components (small $\mu_j$) and damping
the rough ones (large $\mu_j$) where the noise sits; a larger $\lambda$ smooths more.

The obvious initial choice is the $\lambda$ that minimizes error. Since $\sigma$ is known,
Stein's unbiased risk estimate (SURE)~\citep{stein1981estimation} gives the smoother's MSE:
\begin{equation}
\widehat{\mathrm{MSE}}(\lambda)=\sum_j c_j^2\Big(\tfrac{\lambda\mu_j}
{1+\lambda\mu_j}\Big)^2 + 2\sigma^2\sum_j\tfrac{1}{1+\lambda\mu_j},
\qquad c=U^\top\htil,
\label{eq:sure}
\end{equation}

However, this is the wrong target by itself since selection depends only on the \emph{ranking} of $\hh$, not on its values, and the two optima differ. The $\lambda$ that best preserves the top-$k$ ranking is $3$--$6\times$ larger than the SURE value across budgets on the benchmark of \S\ref{sec:est} (shown in \S\ref{sec:lambda-exp}). Heavier smoothing flattens the peaks, which the ranking ignores, while it denoises the middle of the ordering where selection would potentially makes its mistakes. The mismatch is even larger for \GRMLE{}, because the simplex projection in~\eqref{eq:grmle} already removes noise that SURE's linear-smoother MSE still charges for.

We therefore do not minimize MSE, rather we set $\lambda$ so that the smoother's effective degrees of freedom $\mathrm{df}(\lambda)=\mathrm{tr}(S_\lambda)=\sum_j 1/(1+\lambda\mu_j)$ match the number of occupied vote regions, estimated by the positive support of the simplex-MLE:
\begin{equation}
\lambda^\star \;=\; \arg\min_{\lambda}\ \big|\,\mathrm{df}(\lambda) -
\hat r\,\big|,\qquad
\hat r = \big|\{\, j : (\Pi_{\Delta_N}\htil)_j > 0\,\}\big| .
\label{eq:df}
\end{equation}
The count $\hat r$ shrinks as the noise grows, so the rule smooths more at tight
budgets on its own. The rule has one constant, the multiplier $\dfscale$ in the target $\mathrm{df}=\dfscale\,\hat r$. We fixed $\dfscale=1$ before the end-to-end runs, from a pre-study that simulates the variation step in embedding space, and use it for every corpus and budget (\S\ref{sec:lambda-exp}). Our implementation evaluates $\mathrm{df}(\lambda)$ from the smallest eigenvalues only ($150$ in the end-to-end runs) and assigns the largest of them to the remaining modes. This overestimates $\mathrm{df}(\lambda)$, so the selected $\lambda$ is larger than the exact solution of~\eqref{eq:df}.

Inside the PE loop there is one more effect: the denoised histogram is not ranked
once; it decides which regions survive to the next generation. Smoothing heavier
than~\eqref{eq:df}, such as the one-shot ranking optimum near $\hat r/4$, improves
a single round but hurts the final result (\S\ref{sec:lambda-exp}). A likely reason, which we state as a hypothesis, is that too few regions survive and the loop under-explores candidates. The best $\lambda$ for MSE, for one-shot ranking, and for the closed loop are thus three different values, and \eqref{eq:df} targets the closed loop. Both~\eqref{eq:sure} and~\eqref{eq:df} use only $\sigma$, the graph, and $\htil$, so choosing $\lambda$ costs no additional privacy.


\section{Evaluations}
\label{sec:exp}

We evaluate \GRMLE{} primarily on three questions: \textbf{Q1 (histogram recovery):} how well does each method recover the true vote histogram from its DP release, as a post-processing function of the privacy budget? \textbf{Q2 (end-to-end generation):} does better selection from denoising improve the privacy-utility trade-off of the full PE loop?  \textbf{Q3 (choosing $\lambda$)}: how do we choose $\lambda$ with three objectives hence three optima?

To provide a fair comparison, all methods share identical DP setup (cosine nearest-neighbor votes, Gaussian mechanism (with same $\sigma$), uniform budget split); the only thing that varies is the selection step, so every reported difference is attributable to selection alone. While an exhaustive enumeration of every conceivable evaluation configuration across a practically unbounded space of models and datasets approximates the hardness of counting all stars of our galaxy individually, we constrain our evaluation, to the best of our efforts, to AG News~\citep{zhang2015character} and DBpedia~\citep{auer2007dbpedia} as evaluation datasets, \texttt{Qwen3-32B} as generator model and \texttt{all-MiniLM-L6-v2} as embedding model to validate our method empirically.

\subsection{Detailed Experimental Setup}
\label{app:details}
\textbf{Privacy accounting.} The only privacy-consuming step is the Gaussian
mechanism releasing the vote histogram and this is natively $\rho$-zCDP
($\sigma=\sqrt{T/\rho}$ under $\Delta_2=\sqrt2$ bounded DP, per-iteration split $\rho_t=\rho/T$), so we report the
total zCDP budget $\rho$ throughout. Each $\rho$ implies $(\eps,\delta)$-DP via
$\eps=\rho+2\sqrt{\rho\log(1/\delta)}$~\citep{bun2016concentrated}; the guarantee
is stated in $\rho$ and this bound is used only for cross-reference. All $\eps$ values in the paper use this conversion: 1) in \S\ref{sec:est}, one release per budget ($\sigma=1/\sqrt{\rho}$) with $\delta{=}3.5{\times}10^{-5}$:
$\rho{=}0.004,0.01,0.02,0.04,0.1,0.2,0.6$
($\eps{=}0.41,0.65,0.93,1.32,2.13,3.07,5.56$); 2) in \S\ref{sec:pe}, $\delta{=}10^{-5}$:
$\rho{=}0.0035,0.0127,0.0467,0.169$ ($\eps{=}0.40,0.78,1.51,2.96$). \\

\textbf{Embeddings.} All text is embedded with \texttt{all-MiniLM-L6-v2}
($d=384$), as in the reference AugPE/MAPLE implementation. \\

\textbf{Estimation benchmark.}
Synthetic geometry: $M=2000$ candidates and $N=4000$ private points drawn; kNN graph: $k=15$, Gaussian
kernel with median-distance bandwidth. $\lambda$ grids: log-spaced,
$80$ points. Reported over $8$ seeds. \\

\textbf{PE runs.} $T=5$ iterations, $M=2000$ candidates per round, $N_{\mathrm{priv}}=5000$,
$\delta=10^{-5}$, uniform zCDP split $\rho_t=\rho/T$, top-$N$ selection, $5$ seeds.
Generation uses \texttt{Qwen3-32B} (temperature $1.0$) via the AugPE variation API with $L=2$:
the $n_{\mathrm{syn}}=1000$ retained samples are kept and each is paraphrased once, which gives the next
pool of $2000$ candidates. The first pool is $2000$ samples generated from the generator's prior
per category (the MAPLE-style domain mismatch). The kNN graph uses $k=10$. \\

\subsection{Q1: Histogram recovery}
\label{sec:est}
\begin{table}[ht!]
\centering\small
\caption{\textbf{Histogram recovery} (normalized MSE, lower better; and top-$k$ selection Jaccard, higher better), mean over 8 seeds.}
\label{tab:est}
\resizebox{\columnwidth}{!}{%
\begin{tabular}{lccccccc}
\toprule
nMSE $\downarrow$ & $\rho=0.004$ & $\rho=0.010$ & $\rho=0.020$ & $\rho=0.040$ & $\rho=0.100$ & $\rho=0.200$ & $\rho=0.600$ \\ \midrule
AugPE (w/ clip) & 6.368 & 2.629 & 1.360 & 0.708 & 0.300 & 0.157 & 0.056 \\
SimplexMLE & 1.591 & 0.975 & 0.641 & 0.404 & 0.206 & \textbf{0.119} & \textbf{0.048} \\
GraphDenoise (ours) & 0.723 & 0.540 & 0.416 & 0.314 & 0.212 & 0.156 & 0.098 \\
GRE (ours) & \textbf{0.634} & \textbf{0.484} & \textbf{0.379} & \textbf{0.291} & \textbf{0.199} & 0.149 & 0.095 \\
\midrule
Jaccard $\uparrow$ & $\rho=0.004$ & $\rho=0.010$ & $\rho=0.020$ & $\rho=0.040$ & $\rho=0.100$ & $\rho=0.200$ & $\rho=0.600$ \\ \midrule
AugPE (w/ clip) & 0.379 & 0.400 & 0.422 & 0.450 & 0.498 & 0.537 & 0.628 \\
SimplexMLE & 0.367 & 0.385 & 0.410 & 0.432 & 0.492 & 0.537 & 0.628 \\
GraphDenoise (ours) & \textbf{0.445} & \textbf{0.475} & \textbf{0.497} & \textbf{0.526} & \textbf{0.567} & \textbf{0.606} & \textbf{0.676} \\
GRE (ours) & 0.419 & 0.453 & 0.482 & 0.515 & 0.558 & 0.601 & 0.675 \\
\bottomrule\end{tabular}%
}
\end{table}
\textbf{Setup.} We use a controlled clustered geometry ($M=2000$ candidates,
$N=4000$ private points, $d=64$, $12$ clusters) with a known clean histogram
$h$ that is sparse and graph-smooth. We release $\htil$
at seven budgets and score each estimator against $h$ by normalized MSE, top-$k$
Jaccard (the quantity top-$N$ selection acts on),
over $8$ seeds. We compare AugPE's clip, the simplex-MLE~\citep{pemeans2026}, our
graph-only GraphDenoise, and \GRMLE{}.

As shown in Table~\ref{tab:est}, at $\rho\le0.1$
\GRMLE{} has the lowest nMSE, $5.4\times$ below clip and $2\times$ below the
simplex-MLE at $\rho=0.010$. The nMSE ranking reverses as the noise decreases: at $\rho\ge0.2$ the
simplex-MLE has the lowest nMSE, and at $\rho=0.6$ clip is also below \GRMLE{}. On top-$k$ Jaccard,
graph-only GraphDenoise is the highest at every budget and \GRMLE{} is second, $0.001$ to $0.026$ below it;
both are above clip at every budget. The simplex-MLE never improves Jaccard over clip, because the
projection $x_j=\max(\htil_j-\tau,0)$ is a monotone map of $\htil$ and changes a ranking only through ties.
The benchmark histogram is graph-smooth by construction, so Table~\ref{tab:est} shows what the estimators recover when the smoothness assumption holds.
Lower error and better ranking are distinct objectives (\S\ref{sec:lambda-exp}).

\subsection{Q2: End-to-end Private Evolution}
\label{sec:pe}
\begin{figure}[t]
\centering
\figorbox{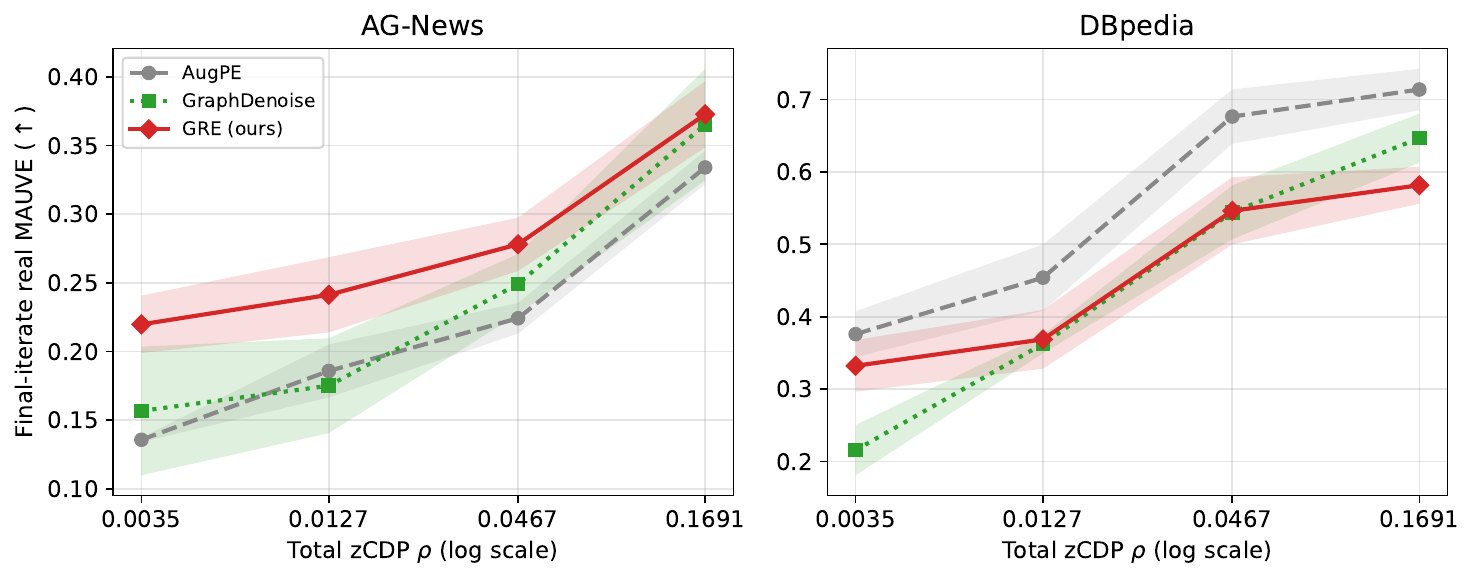}{\textwidth}
\caption{\textbf{End-to-end privacy--utility on text generation.} Final 
MAUVE vs.\ total zCDP $\rho$ (log scale), top-$N$ selection, mean over $5$ seeds
(shaded s.e.), \texttt{Qwen3-32B} generation. \GRMLE{} is above AugPE
at every budget on AG News (left) and below it at every budget on DBpedia (right).}
\label{fig:pq}
\end{figure}

\textbf{Setup.} We run the full PE loop with \texttt{Qwen3-32B} generation under the configuration of
\S\ref{app:details} and score the final synthetic set against the private set with
MAUVE~\citep{pillutla2021mauve}, computed with the standard procedure over the shared
\texttt{all-MiniLM-L6-v2} embedding space ($20$ k-means buckets, fixed
seed); higher is closer. MAUVE is computed only after the loop finishes and is
never fed back into selection. Following MAPLE's domain-mismatch setting, the
initialization is sampled from the generator's prior for each category, not
from the private corpus. We report $\rho\in\{0.0035,0.0127,0.0467,0.169\}$ on AG News
and DBpedia.

\textbf{AG News: \GRMLE{} is above AugPE at every budget.} As shown in Figure~\ref{fig:pq}, the mean MAUVE of \GRMLE{}
is above AugPE at all four budgets and in $17$ of $20$ (budget, seed) runs. The gain is
largest at the tightest budget ($+0.084$ at $\rho=0.0035$, $5/5$ seeds) and smallest at
the loosest ($+0.039$ at $\rho=0.169$, $4/5$ seeds). With $5$ seeds the per-budget evidence is limited: the exact paired permutation test reaches its floor $p=0.06$ at $\rho=0.0035$ and $0.0467$ and gives $p=0.38$ and $0.19$ at the other two budgets.
Graph-only GraphDenoise is within noise of AugPE ($+0.017$, $9/20$). \GRMLE{}
is above GraphDenoise by $+0.041$ on average ($13/20$), which is not significant (sign test $p=0.26$), so these runs do not establish that the simplex constraint adds to the graph penalty in the closed loop. The simplex projection alone is not a separate arm under top-$N$ selection: it is a monotone map of $\htil$ and selects AugPE's set up to ties.

\textbf{DBpedia: \GRMLE{} is below AugPE at every budget.} On DBpedia \GRMLE{} lowers MAUVE by $0.044$, $0.085$, $0.130$, and $0.132$
from the tightest to the loosest budget ($4$ of $20$ runs above AugPE), and GraphDenoise is below AugPE as well. The two largest losses exceed the largest AG News gain. DBpedia's undenoised MAUVE is higher ($0.38$--$0.71$, against $0.14$--$0.33$ on AG News), but two corpora do not establish when \GRMLE{} helps. The fraction $P$ of Proposition~\ref{prop:snr} needs the clean histogram, so it is not available under DP, and we have no rule computed from DP outputs for when to enable \GRMLE{}. Its use on a new corpus should first be validated on a public proxy.

\subsection{Q3: Choosing $\lambda$: three misaligned objectives}
\label{sec:lambda-exp}

\textbf{Setup.} We fix the estimator at \GRMLE{} and vary only the
$\lambda$-selection rule (Table~\ref{tab:lambda}): SURE, the default $df$ target, and scaled $df$ targets.
\begin{table}[t]
\centering\small
\caption{\textbf{$\lambda$ ablation} (\GRMLE{} estimator fixed; nMSE lower better, Jaccard/MAUVE higher better). nMSE and Jaccard are on the estimation benchmark (6 seeds) at three budgets; MAUVE is the end-to-end closed-loop top-$N$ score from generation (AG News, $\rho{=}0.0035$, 3 seeds), measured only for the $df$ scalings (``--'' = skipped in the generation).}
\label{tab:lambda}
\resizebox{\columnwidth}{!}{%
\begin{tabular}{lccccccc}
\toprule
 & \multicolumn{2}{c}{$\rho=0.010$} & \multicolumn{2}{c}{$\rho=0.040$} & \multicolumn{2}{c}{$\rho=0.200$} &  $\rho{=}0.0035$\\
$\lambda$ rule & nMSE & Jac & nMSE & Jac & nMSE & Jac & MAUVE \\ \midrule
SURE (MSE-opt., unconstrained) & 0.467 & 0.495 & 0.304 & 0.535 & 0.131 & 0.594 & -- \\
\textbf{df $=\hat r$ (default)} & 0.480 & 0.455 & 0.290 & 0.515 & 0.148 & 0.603 & \textbf{0.24} \\
df $=\hat r/2$ & 0.467 & 0.494 & 0.354 & 0.558 & 0.266 & 0.636 & 0.11 \\
df $=\hat r/4$ & 0.540 & 0.519 & 0.471 & 0.579 & 0.409 & 0.633 & 0.05 \\
df $=2\hat r$ & 0.628 & 0.417 & 0.339 & 0.465 & 0.121 & 0.541 & 0.14 \\
\bottomrule\end{tabular}%
}
\end{table}

As the results indicate, 1) one-shot ranking wants more smoothing than estimation where the SURE rule minimizes recovery error, but stronger smoothing keeps improving one-shot top-$k$ Jaccard past that point. The ranking optimum sits at roughly $3$--$6\times$ the SURE strength, and at $4.6$--$21\times$ the constrained estimator's MSE optimum. We interpret this as that the simplex projection already does part of the denoising, so SURE over-smooths as a negative effect; 2) The closed loop wants less than one-shot ranking, shown in the closed-loop MAUVE column
of Table~\ref{tab:lambda} which is an inverted-U peaking at the default target
$\dfscale{=}1$ (Eq.~\ref{eq:df}) in our testing: heavier smoothing (df $=\hat r/2,\hat r/4$) and lighter smoothing (df $=2\hat r$) each reduce MAUVE by about $0.10$ or more, so the one-shot ranking optimum already over-smooths the loop.

\textbf{Scope of this evidence.} We fixed $\dfscale=1$ before the end-to-end runs, from a pre-study that simulates the variation step in embedding space on the same two corpora; the MAUVE column of Table~\ref{tab:lambda} was measured afterwards and did not change it. The column covers one corpus, one budget, and $3$ seeds, so it does not show that $\dfscale=1$ is closed-loop optimal elsewhere, and on DBpedia the default rule hurts (\S\ref{sec:pe}). SURE-selected $\lambda$ was not run end-to-end. The pre-study and this sweep select a hyperparameter on private corpora without charging privacy. In deployment such tuning consumes budget~\citep{papernot2022hyperparameter}, so $\dfscale$ should be fixed a priori or tuned on public data.

In summary, on the benchmark and on AG News, estimation, one-shot ranking, and closed-loop generation each prefer a different $\lambda$.

\section{Related Work}
\label{sec:related}
DP synthetic text splits into DP fine-tuning
\citep{yue2023synthetic,kurakin2023harnessing} and API-only Private Evolution
\citep{lin2024pe,xie2024augpe}. Recent PE work improves the iterative process via
multi-model fusion \citep{zou2025contrastive} or genetic operators
\citep{sun2025dpga} and improves initialization via DP metadata and in-context
learning (MAPLE, \citealp{chien2026maple}); our contribution is complementary: it
changes only the selection step, so it can be combined with any of them since PE's release is fixed by the framework and we optimize the post-processing between release and decision.

Consistency post-processing of DP releases has a long history in query
release: projecting noisy marginals onto a consistent polytope
\citep{barak2007privacy}, hierarchical-histogram consistency \citep{hay2010boosting},
the matrix mechanism \citep{li2015matrix}, maximum-likelihood post-processing under
consistency constraints \citep{lee2015maximum}, and graphical-model estimation from noisy
marginals \citep{mckenna2019graphical,mckenna2022aim}; for PE, \citet{pemeans2026} enforce
a sum-to-$N$ simplex constraint via truncated projection \citep{duchi2008projection}.
All enforce consistency among linear query answers; none uses distances among
synthetic candidates or an embedding-neighbor graph, which is the part we add.

Laplacian/Tikhonov regularization on graphs is
classical \citep{zhou2004regularization,shuman2013emerging}, with SURE-style
parameter selection for linear smoothers \citep{stein1981estimation}. Graph trend filtering
\citep{wang2016trend} uses an $\ell_1$ penalty that preserves isolated peaks. We are not
aware of prior work coupling graph smoothing with a simplex consistency
constraint on a DP release; the three-way dissociation
we observed (\S\ref{sec:lambda-exp}) is absent from that literature.

Selection under noisy directions in evolutionary computation studies how
noise degrades selection and how averaging compensates
\citep{arnold2003noisy,jin2005evolutionary}. Our closed-loop finding, that
denoising strong enough to maximize per-round accuracy can under-explore across
generations, echoes that exploration--exploitation tension.

\section{Conclusion}
The vote histogram is the only quantity Private Evolution spends privacy on, and the
existing pipeline largely under-utilizes it. We showed that it can be denoised with the
public vote total and the synthetic candidate geometry without another private
query under the public-$N$ convention, and that the smoothing strengths that are best for
estimation, for one-shot ranking, and for the closed loop differ. On a synthetic benchmark the
denoiser recovers the histogram better than clipping and the simplex projection at tight budgets.
End-to-end, it improves MAUVE on AG News at every budget. The method is post-processing
of the existing DP release, so it is compatible with PE-family pipelines. Extensions include
penalties that preserve isolated vote peaks, such as the combinatorial Laplacian or graph trend filtering.

\textbf{Limitations.} The end-to-end benefit is dataset-dependent: \GRMLE{} improves MAUVE on AG News and lowers it by $0.04$ to $0.13$
on DBpedia. We have no explanation that separates the two cases and no rule computed from DP outputs that predicts them.
The default smoothing rule is validated in the closed loop on one corpus and one budget.
We report two corpora, one generator, one embedder, and MAUVE as the only generation metric.
Whether the method helps when the generator is far from the private distribution
(e.g., business-specific internal data) is untested.

\newpage
\section*{Use of Large Language Models}
\ifnum\arxivversion=1
We disclose how large language models (LLMs) were used in this work.
\else
In accordance with the ICLR~2027 policy on the use of large language models
(LLMs), we disclose how LLMs were used in this work.
\fi The authors take full
responsibility for all content, claims, proofs, code, and experimental results,
including any produced with the aid of LLMs, and have verified them
independently.

\paragraph{Research, proofs, and code.}
LLMs are used for the research ideation process on what could further improve the current state-of-the-art DP-based private evolution algorithms. The research idea of using post-processing property of DP combined with constraints of histogram simplex and candidate graph smoothing are from authors but refined with aid of LLMs.

LLM-based coding assistants were used to help implement and audit the
experimental code (the Private Evolution loop, the \GRMLE{} convex solver, the
differential-privacy accounting, and the evaluation harness), and to help draft
and check the Lean~4/Mathlib formalization of the machine-checked results in
Appendix~\ref{app:lean}. They were also used while
developing and refining the theoretical statements
(Propositions~\ref{prop:pp},~\ref{prop:gen} and Theorem~\ref{prop:mse}) and their proofs. All theorem
statements, proofs, and the Lean development were reviewed by the authors; the
Lean proofs are additionally machine-checked (no
\texttt{sorry}/\texttt{admit}/\texttt{axiom}), and every reported number was
traced to the code that produced it.

\paragraph{Writing and figures.}
LLMs were used to revise for clarity and syntax as well as to help produce and
refine result figures, and to assist with literature summarization and reference
formatting. No text was included without author review.

\paragraph{LLMs as an object of study.}
Separately from the authoring assistance above, open-source LLMs are a studied
component of the method itself: text generation uses \texttt{Qwen3-32B} and embeddings use \texttt{all-MiniLM-L6-v2}, as
described in the experiments. These uses are
part of the experimental design.
\newpage
\bibliographystyle{iclr2027_conference}
\bibliography{refs}
\appendix
\newpage
\section{Proofs}
\label{app:proofs}
This section contains the paper's proofs. A companion Lean~4 development
(Appendix~\ref{app:lean}) machine-checks the risk-derivative identity of
Theorem~\ref{prop:mse} in its spectral/trace form. The remaining claims---differential
privacy, the convex-equivalence of Proposition~\ref{prop:gen}, and the SURE
identity---are established here or by cited results, not formalized.

\begin{proof}[Proof of Proposition~\ref{prop:pp} (post-processing of DP histograms)]
The mechanism releases $\htil = h + \mathcal N(0,\sigma^2I)$, which is
$\rho_t$-zCDP by the Gaussian mechanism with $\Delta_2(h)=\sqrt2$ under bounded
(replacement) adjacency: neighboring datasets swap one record keeping the size $N$
fixed and public, so a swap moves one vote between two bins. The synthetic population $S_t$ is produced from
the previous iteration's output, which is itself
a function of prior DP releases and of public randomness (the variation API and
resampling use only $\htil$ and fresh randomness, never the raw private set).
Hence $\Lg=\Lg(S_t)$ and $N$ are public given the transcript of DP releases. The
estimator $\hh=\arg\min_{x\in\Delta_N}\tfrac12\norm{x-\htil}^2+\tfrac\lambda2
x^\top\Lg x$ is a deterministic function of $(\htil,\Lg,N,\sigma)$, and the resampling
that produces the selection $w$ is a \emph{data-independent Markov kernel} applied to
$\hh$ (it uses only $\hh$ and fresh randomness, never the private set).
Post-processing immunity of DP covers both deterministic maps and data-independent
randomization, so releasing $\hh$ and $w$ incurs no privacy
cost beyond the $\rho_t$ already charged for $\htil$. Composition over $T$
iterations therefore yields the same total $\rho=\sum_t\rho_t$ as vanilla PE.
\end{proof}

\begin{proof}[Proof of Proposition~\ref{prop:gen}]
(i) At $\lambda=0$ the penalty vanishes and \eqref{eq:grmle} becomes
$\arg\min_{x\in\Delta_N}\tfrac12\norm{x-\htil}^2$, the Euclidean projection of
$\htil$ onto the scaled simplex $\Delta_N=\{x\ge 0,\mathbf 1^\top x=N\}$. This is
the exact $O(M\log M)$ simplex projection of \citet{duchi2008projection}, which
\citet{pemeans2026} approximate by truncation; it is also the MLE of $h$ under
isotropic Gaussian noise subject to the two public constraints, since the
negative log-likelihood is $\tfrac1{2\sigma^2}\norm{x-\htil}^2$ up to constants
and the feasible set is $\Delta_N$. (ii) Relaxing the constraint set
(optimizing over all of $\R^M$) makes \eqref{eq:grmle} an unconstrained strictly
convex quadratic; setting its gradient $(x-\htil)+\lambda\Lg x$ to zero gives the
unique minimizer $\hh=(I+\lambda\Lg)^{-1}\htil$, the graph-only Laplacian
smoother. Thus \GRMLE{} exactly recovers the simplex estimator at $\lambda=0$ and
recovers the graph-only smoother after relaxing the simplex constraints.
\end{proof}

\begin{proof}[Proof of Theorem~\ref{prop:mse} (smoothing strictly helps)]
Write $\Lg=U\,\mathrm{diag}(\mu)\,U^\top$ and $c=U^\top h$ (clean spectral
coefficients). The smoother acts spectrally with factors
$a_j(\lambda)=1/(1+\lambda\mu_j)$, so the risk decomposes into bias and variance:
\[
R(\lambda) \;=\; \sum_j (1-a_j)^2 c_j^2 \;+\; \sigma^2\sum_j a_j^2 .
\]
Differentiating with $a_j'(\lambda) = -\mu_j a_j^2$:
\[
R'(\lambda) \;=\; \sum_j 2(1-a_j)\,\mu_j a_j^2\, c_j^2 \;-\;
2\sigma^2 \sum_j \mu_j a_j^3 .
\]
At $\lambda=0$ every $a_j=1$, so the bias term vanishes and
$R'(0) = -2\sigma^2\sum_j\mu_j = -2\sigma^2\,\mathrm{tr}(\Lg)$. For the symmetric
positive semidefinite $\Lg$ (normalized Laplacian of the symmetrized graph) the
eigenvalues satisfy $\mu_j\ge 0$, so $\Lg\neq 0$ gives $\mathrm{tr}(\Lg)>0$ and
$R'(0)<0$ whenever $\sigma>0$. Hence the risk strictly decreases for small $\lambda>0$. The derivative scales linearly in $\sigma^2$. The second-order
Taylor expansion has variance-curvature terms and the pure bias contribution
$\lambda^2 h^\top\Lg^2h + o(\lambda^2)$, giving the stated local dependence of
the achievable gain. This argument needs no smoothness assumption on $h$.
\end{proof}

\begin{proof}[SURE identity of \eqref{eq:sure}]
For a linear estimator $\hh=S\htil$ with $\htil\sim\mathcal N(h,\sigma^2 I)$,
Stein's lemma gives the unbiased risk estimate
$\widehat{\mathrm{MSE}}=\norm{S\htil-\htil}^2+2\sigma^2\,\mathrm{tr}(S)-M\sigma^2$.
Substituting the spectral form $S_\lambda=U\mathrm{diag}(1/(1+\lambda\mu_j))U^\top$
and $c=U^\top\htil$: $\norm{S_\lambda\htil-\htil}^2=\sum_j c_j^2
(\lambda\mu_j/(1+\lambda\mu_j))^2$ and $\mathrm{tr}(S_\lambda)=\sum_j
1/(1+\lambda\mu_j)$, which yields \eqref{eq:sure} after dropping the constant
$-M\sigma^2$. Minimizing this estimate over a grid gives the SURE-selected
smoother. Our implementation uses the leading eigenpairs and a tail
approximation for large graphs; the displayed identity is the full-spectrum
formula.
\end{proof}

\begin{proof}[Proof of Proposition~\ref{prop:snr}]
Work in the Laplacian eigenbasis. Mode $j$ of the release is
$\tilde c_j=c_j+\sigma z_j$ with $z_j\sim\mathcal N(0,1)$ independent. Linear
shrinkage $a\tilde c_j$ has risk $(1-a)^2c_j^2+a^2\sigma^2$, minimized at
$a_j^\star=c_j^2/(c_j^2+\sigma^2)$ with minimum $c_j^2\sigma^2/(c_j^2+\sigma^2)$.
The unshrunk estimate ($a=1$) has risk $\sigma^2$, so optimal shrinkage cuts the
mode's risk by $1-c_j^2/(c_j^2+\sigma^2)=\sigma^2/(c_j^2+\sigma^2)$, which exceeds
$\tfrac12$ iff $\sigma^2>c_j^2$. For (ii), as $\sigma$ increases the set
$\{j:\sigma^2>c_j^2\}$ only grows, so the numerator
$\sum_j c_j^2\mathbf 1[\sigma^2>c_j^2]$ is non-decreasing in $\sigma$; the
denominator $\sum_j c_j^2$ is independent of $\sigma$, hence $P$ is non-decreasing
in $\sigma$, and with $\sigma^2=1/\rho_t$, as $\rho_t$ decreases. $P$ uses $c_j$ and $\sigma$ but not the eigenvalues $\mu_j$,
so it does not determine the smoother's action or top-$N$ recovery.
\end{proof}

\section{Machine-checked proofs (Lean~4)}
\label{app:lean}

We accompany the paper with a \emph{Lean~4} proof project
(toolchain \texttt{leanprover/lean4:v4.33.1}) that machine-checks the results listed below. It builds green and contains no \texttt{sorry}, \texttt{admit},
or \texttt{axiom}; \texttt{\#print axioms} on the theorems below reports only
Lean's standard \texttt{propext}, \texttt{Classical.choice}, and \texttt{Quot.sound}.
We state precisely which results are machine-checked and which are proved on paper
or cited.

\paragraph{Machine-checked in Lean.}
\begin{itemize}[leftmargin=1.4em,itemsep=2pt]
  \item \textbf{Theorem~\ref{prop:mse} ($R'(0)=-2\sigma^2\,\mathrm{tr}(\Lg)$), full spectral/trace form.}
  Writing the one-mode risk as $r(\lambda)=(1-a)^2c^2+\sigma^2a^2$ with
  $a=(1+\lambda\mu)^{-1}$, we prove the calculus step
  \texttt{hasDerivAt\_modeRisk\_zero}: $r'(0)=-2\sigma^2\mu$ (via Mathlib's
  \texttt{HasDerivAt} API---the reciprocal rule, then the square/product/sum
  rules), assemble it over the spectrum
  (\texttt{hasDerivAt\_specRisk\_zero} over a list of eigenpairs and
  \texttt{hasDerivAt\_specRiskFinset\_zero} via \texttt{HasDerivAt.sum}), and
  finally, for a real symmetric matrix $A$, prove
  \texttt{hasDerivAt\_specRisk\_trace\_zero}:
  $\tfrac{d}{d\lambda}\big|_{0}\sum_i r_i(\lambda) = -2\sigma^2\,\mathrm{tr}(A)$,
  using \texttt{Matrix.IsHermitian.trace\_eq\_sum\_eigenvalues} to identify
  $\sum_j\mu_j=\mathrm{tr}(A)$. This is the faithful, machine-checked statement of
  $R'(0)=-2\sigma^2\,\mathrm{tr}(\Lg)$ for the unconstrained smoother.
  \item \textbf{Proposition~\ref{prop:snr}, algebraic parts.}
  \texttt{shrinkage\_halving}: the inequality that a shrinkage factor
  $c^2/(c^2+\sigma^2)$ exceeds $\tfrac12$ iff $c^2>\sigma^2$ (equivalently
  $\sigma^2/(c^2+\sigma^2)>\tfrac12$ iff $\sigma^2>c^2$); Lean checks the inequality,
  not that this factor is MSE-optimal (proved on paper). \texttt{P\_numer\_mono}: the
  numerator $\sum_j c_j^2\mathbf 1[\sigma^2>c_j^2]$ is non-decreasing in $\sigma$.
  \item \textbf{Structural roles (Proposition~\ref{prop:gen}, logical form).}
  A small type encodes the two structures an estimator may enforce (the count
  total and graph geometry); it is checked that \GRMLE{} has both while the
  count-only and graph-only estimators each have exactly one. This is the Boolean
  feature table, not the convex first-order conditions.
  \item \textbf{Post-processing (Proposition~\ref{prop:pp}, logical form) and objective
  dissociation.} It is checked that composing a deterministic and a randomized map
  preserves an input-independence predicate (the closure shape of post-processing,
  a toy leakage model, \emph{not} measure-theoretic DP), and that three tuning
  targets can be pairwise distinct (the logical possibility behind the
  MSE / one-shot-ranking / closed-loop dissociation of \S\ref{sec:lambda-exp}).
\end{itemize}

\paragraph{Proved on paper or cited (not in Lean).}
\begin{itemize}[leftmargin=1.4em,itemsep=2pt]
  \item Proposition~\ref{prop:pp} as a \emph{differential-privacy} statement.
  Mathlib~v4.33.1 has no zCDP / Gaussian-mechanism / DP-composition library, so we
  rely on the standard post-processing theorem
  \citep{dwork2014algorithmic,bun2016concentrated} and the proof of
  Appendix~\ref{app:proofs}; we do \emph{not} axiomatize DP.
  \item The convex first-order conditions of Proposition~\ref{prop:gen}
  ($\lambda=0$ simplex projection; relaxed-constraint graph smoother) and the SURE
  identity~\eqref{eq:sure}, a standard consequence of Stein's lemma
  \citep{stein1981estimation}.
  \item The two proof--practice gaps noted in the main text: Theorem~\ref{prop:mse}
  bounds the \emph{unconstrained} smoother rather than the deployed
  simplex-constrained estimator~\eqref{eq:grmle}, and the deployed SURE selector
  uses leading eigenpairs with a tail approximation whereas~\eqref{eq:sure} is the
  full-spectrum identity.
\end{itemize}

\paragraph{Build.} The project consists of two
Lake packages: \texttt{lean\_grmle\_mathlib} (Mathlib-backed; the
\texttt{RiskDerivative} results above, including the matrix/trace form of
Theorem~\ref{prop:mse}; builds from
the committed \texttt{lake-manifest.json} via \texttt{lake exe cache get}) and
\texttt{lean\_grmle\_proofs} (dependency-free; the structural, post-processing,
and dissociation shapes). Both build with \texttt{lake build} under Lean~4.33.1
with no \texttt{sorry}/\texttt{admit}/\texttt{axiom}. In short: Theorem~\ref{prop:mse}
(matrix/trace form) is machine-checked;
Propositions~\ref{prop:pp} and~\ref{prop:gen}'s convex step and~\eqref{eq:sure} are
proved on paper or cited as standard results.

\end{document}